\documentclass[10pt]{article}
\usepackage[paperwidth=8.5in,paperheight=11in,textwidth=5in,textheight=7.8in,centering]{geometry}
\usepackage[utf8]{inputenc}
\usepackage[T1]{fontenc}
\IfFileExists{newtxtext.sty}{\usepackage{newtxtext,newtxmath}}{\usepackage{mathptmx}}
\usepackage{amsmath}
\usepackage{graphicx}
\usepackage{booktabs,array}
\usepackage{xcolor}
\usepackage[labelsep=period,font=small,skip=4pt]{caption}
\usepackage{fancyhdr}
\usepackage[hidelinks]{hyperref}
\usepackage{url}
\usepackage[authoryear,sort]{natbib}
\setcitestyle{square,aysep={,},yysep={;}}
\numberwithin{equation}{section}

\newcommand{\figfile}[2][\textwidth]{\IfFileExists{#2}{\includegraphics[width=#1]{#2}}{\fbox{\parbox[c][1.6in][c]{0.95\textwidth}{\centering\textcolor{red}{Figure to be redrawn manually: \texttt{\detokenize{#2}}}}}}}
\makeatletter
\renewcommand\section{\@startsection{section}{1}{\z@}{-14pt plus -2pt}{6pt}{\normalfont\normalsize\bfseries}}
\renewcommand\subsection{\@startsection{subsection}{2}{\z@}{-12pt plus -2pt}{4pt}{\normalfont\normalsize\bfseries\itshape}}
\renewcommand\@seccntformat[1]{\csname the#1\endcsname.\quad}
\makeatother
\begin{document}
\thispagestyle{plain}
\noindent{\footnotesize International Journal of Computational Materials Science and Engineering\\
\copyright\ World Scientific Publishing Europe Ltd.}
\vspace{18pt}
\begin{center}
{\large\bfseries Machine-Learning Interatomic Potentials for Heavy-Element Adsorption: Hg on Graphene as a First Step Toward Superheavy Elements}\\[14pt]
{\normalsize Shiladitya Karmakar\textsuperscript{*}}\\[2pt]
{\footnotesize\itshape Department of Chemistry, School of Sciences and Humanities, SR University,\\ Ananthasagar, Hasanparthy, Warangal, Telangana 506371, India\\ shiladitya@sru.edu.in}\\[8pt]
{\normalsize Miroslav Ilia\v{s} and Dipayan Sen}\\[2pt]
{\footnotesize\itshape Bogoliubov Laboratory of Theoretical Physics, Joint Institute for Nuclear Research,\\ Joliot-Curie 6, Dubna, Moscow Oblast 141980, Russia\\ milias@theor.jinr.ru, dsen@theor.jinr.ru}\\[8pt]
{\footnotesize \textsuperscript{*}Corresponding author}\\[8pt]
\end{center}
\begin{quote}\small Pretrained universal machine-learning interatomic potentials (MLIPs) exhibit poor coverage for heavy and superheavy elements (SHEs), while suitable DFT pseudopotentials for such elements also remain scarce. This motivates the development of targeted, narrowly scoped MLIPs trained from scratch on small, carefully curated datasets. As a first step, we construct and validate an MLIP workflow from scratch for Hg, the lighter group-12 homologue of copernicium, using a single Hg adatom on graphene as the test system. Reference data are computed with Quantum ESPRESSO at the PBE+D4 level, which reproduce the site ordering of all-electron results. Seven representative architectures, namely GAP, DeePMD-kit, ALIGNN-FF, NequIP, Allegro, MACE and SevenNet, are trained from scratch on a narrow 81-frame dataset and evaluated with comparable protocols. All potentials reproduce the adsorption geometries to within 0.05~\AA{}, whereas adsorption energies deviate by up to 55~meV. The spread is traced to sparse sampling of the dissociation limit rather than to the architectures. For weakly bound heavy-element adsorbates, coverage of the desorption coordinate in the reference data therefore matters more than the choice of model. The openly available workflow provides a validated starting point for developing targeted MLIPs for SHEs.\par\medskip
\noindent\textit{Keywords}: Machine-learning interatomic potentials; superheavy elements; mercury; graphene; adsorption; density functional theory; equivariant neural networks.\end{quote}

\section{Introduction}
Superheavy elements (SHEs, $Z \geq 104$) can be produced only one atom at a time, and their chemistry is therefore probed mainly by gas-phase adsorption chromatography, in which the adsorption behavior of single atoms on gold or quartz surfaces is compared with that of their lighter homologues \citep{eichler2007,yakushev2014}. Strong relativistic effects can make an SHE behave differently from what its position in the periodic table suggests, so the interpretation of these experiments relies heavily on theory. At present, that theory consists mainly of relativistic density functional theory (DFT) calculations of static adsorption energies on clusters or periodic slabs \citep{pershina2022,ryzhkov2025}. Finite-temperature effects, surface diffusion and adsorption on realistic, defective or amorphous surfaces remain largely out of reach at the DFT level because of its computational cost.

Machine-learning interatomic potentials (MLIPs) offer a route around this cost \citep{behler2007,behler2021}. An MLIP writes the total energy as a sum of atomic contributions, each depending on the species and local environment of an atom within a cutoff radius, and obtains forces as the negative gradient of that energy. Trained on DFT energies and forces, it reproduces the reference potential energy surface at a small fraction of the cost and can be used for geometry optimization and molecular dynamics. Architectures differ chiefly in how the atomic environment is represented: GAP \citep{bartok2010,bartok2015} combines fixed SOAP descriptors \citep{bartok2013} with Gaussian-process regression; DeePMD-kit \citep{zhang2018,wang2018} learns descriptors without message passing; ALIGNN-FF \citep{choudhary2023} is an invariant graph network with explicit bond angles; and NequIP \citep{batzner2022}, Allegro \citep{musaelian2023}, MACE \citep{batatia2022} and SevenNet \citep{park2024} are E(3)-equivariant networks that differ in locality, body order and parallelization. Because an MLIP is a surrogate for its reference method, it inherits both the strengths and the limitations of the level of theory and of the data on which it is trained.

For SHEs, none of these models can be used off the shelf. ``Universal'' potentials such as MACE-MP-0 \citep{batatia2024}, CHGNet \citep{deng2023} and M3GNet \citep{chen2022} are trained on databases that contain no SHEs, and even within their training domain they show systematic softening away from equilibrium \citep{deng2025}. Moreover, the PSlibrary pseudopotential set used in this work ends at Pu \citep{dalcorso2014}, so even generating reference data for SHEs with standard periodic codes is not straightforward. MLIPs for SHEs must therefore be trained from scratch on small datasets generated for the purpose. How different architectures behave in this data-scarce regime, and what the reference data must contain, has not been established.

We attempt to address some of these questions using Hg, the lighter group-12 homologue of copernicium (Cn, element 112), as a proxy. A single Hg adatom on graphene is a suitable test case for three reasons. First, the system is small (19 atoms), so the complete pipeline from DFT data generation to training and evaluation runs on modest hardware. Second, an all-electron reference exists \citep{fenta2021}, which allows the DFT data to be validated before any model is trained. Third, Hg physisorbs weakly on a very flat potential energy surface; this is a demanding test of whether an MLIP can resolve small energy differences, which is the regime relevant to volatile SHEs such as Cn and Fl \citep{yakushev2014,pershina2022}.

\begin{figure}[!htbp]
\centering
\figfile{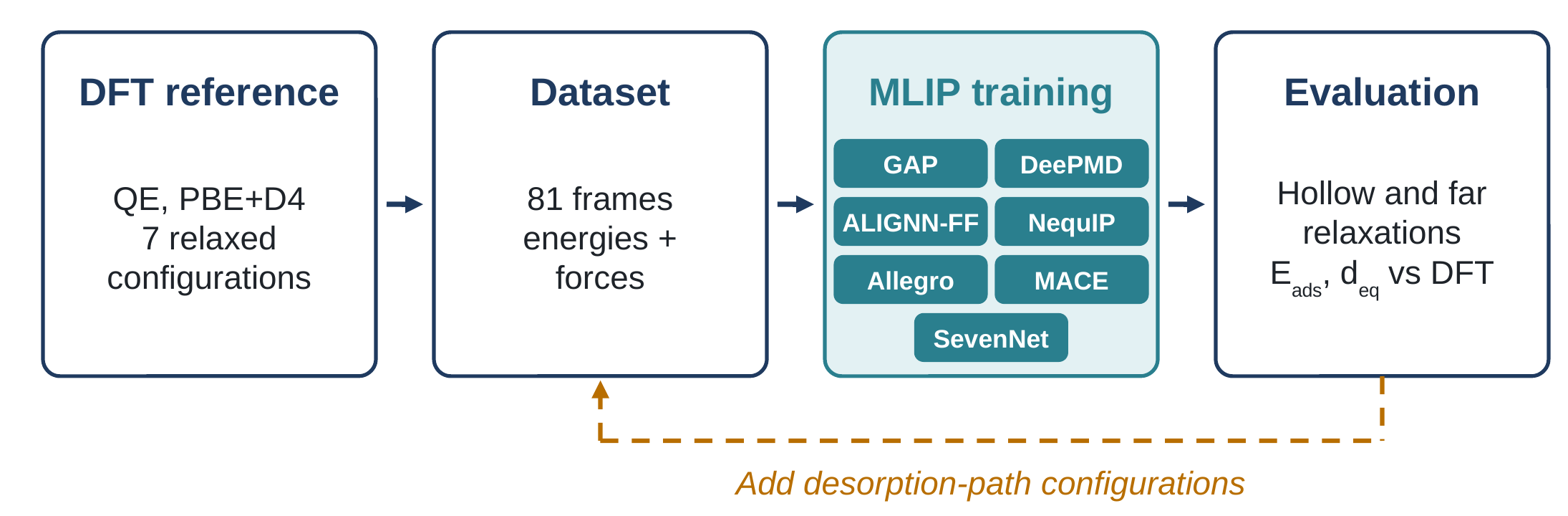}
\caption{Workflow of this study. DFT (PBE+D4) relaxations of a Hg adatom on graphene provide an 81-frame dataset of energies and forces, on which seven MLIP architectures are trained from scratch. Each potential is evaluated by relaxing Hg at the hollow and far sites and comparing $E_{\mathrm{ads}}$ and $d_{\mathrm{eq}}$ with DFT. The dashed arrow indicates the remedy identified here: adding configurations along the desorption coordinate.}
\label{fig:workflow}
\end{figure}

In this work, we generate and validate a PBE+D4 reference dataset for Hg on graphene, train seven MLIP architectures from scratch on it with comparable protocols, and assess them both on static validation errors and on the physical quantities of interest, the adsorption heights and the adsorption energies. We show that every architecture reproduces the equilibrium geometry, whereas the adsorption energy depends on how the dissociation limit is sampled, and we derive from this practical requirements for reference data on weakly bound heavy-element adsorbates. All inputs, scripts, trained models and outputs are openly available \citep{sen2026}. Figure~\ref{fig:workflow} summarizes the workflow.

\section{Methods}\label{sec:methods}
\subsection{DFT reference calculations}\label{sec:dft}
The reference calculations are carried out with DFT using projector-augmented-wave (PAW) pseudopotentials from PSlibrary \citep{dalcorso2014} and the Perdew--Burke--Ernzerhof (PBE) generalized gradient approximation \citep{perdew1996}, as implemented in the plane-wave code Quantum ESPRESSO \citep{giannozzi2009}, driven through the Atomic Simulation Environment (ASE) \citep{larsen2017}. Dispersion interactions are included with the DFT-D4 correction \citep{caldeweyher2019}, whose energy and force contributions are added through the ASE sum calculator. The kinetic-energy cutoffs for the wavefunctions and charge density are 50 and 400~Ry, and the Brillouin zone is sampled with a $3 \times 3 \times 1$ Monkhorst--Pack mesh and a Gaussian smearing of 0.01~Ry. All calculations are spin-unpolarized and scalar-relativistic. Spin--orbit coupling (SOC) is neglected: in the all-electron study of \citet{fenta2021}, including SOC for the isolated Hg adatom changed the adsorption energy and electric field gradient by less than 2\%. This approximation is adequate for Hg but will not hold for its superheavy homologues (Sec.~\ref{sec:she}). 

The graphene sheet was derived from bulk graphite (CCDC 1702249) \citep{vadlamani2014} by removing one layer and constructing a $3 \times 3 \times 1$ supercell containing 18 C atoms ($a = 7.368$~\AA{}) with a cell height of 15~\AA{}, giving a Hg coverage of $\theta = 1/18$ consistent with \citet{fenta2021}. A single Hg atom was placed above the top, bridge and hollow sites, and at an off-center position between the hollow and bridge sites. Two further configurations sample the separation limit: an intermediate frame with Hg initially 5~\AA{} above the hollow site, and a far frame with Hg 7.5~\AA{} above the sheet. Each structure was optimized with the BFGS algorithm \citep{nocedal2006} until the maximum force fell below 0.01~eV/\AA{}. Isolated C and Hg atoms were computed separately to provide the single-atom reference energies ($E_0$) required by several MLIP packages. Following \citet{fenta2021}, the adsorption energy is defined as
\begin{equation}
E_{\mathrm{ads}} = E_{\mathrm{total}} - E_{\mathrm{far}},\label{eq:eads}
\end{equation}
where $E_{\mathrm{far}}$ is the energy of the far configuration, and the equilibrium height $d_{\mathrm{eq}}$ is the distance between Hg and the mean plane of the C atoms along the surface normal.

\subsection{Training dataset}\label{sec:data}
The ASE relaxation trajectories are used as training data, so the dataset contains non-equilibrium configurations sampled along each optimization path together with their DFT total energies and atomic forces. It consists of 81 configurations: top (19), bridge (16), off-center (16), intermediate (16), hollow (12), far (1) and pristine graphene (1). Trajectories can be readily exported to the formats required by each package — extended XYZ, JSON, or grouped NumPy using ASE and JARVIS-Tools. The dataset is kept intentionally minimal, mirroring the data-scarce situation expected for SHEs, where every reference calculation is expensive.

\subsection{MLIP training protocol}\label{sec:train}
Each architecture was trained from scratch; no pretrained or foundation-model components were used at any stage. Where supported, 20\% of the frames were held out for validation with a fixed random seed (123). Tables~\ref{tab:soft}--\ref{tab:loss} list the software, data handling, architecture and training settings, taken directly from the configuration files and run logs in the repository \citep{sen2026}. The settings are close to each code's recommended defaults for a small system rather than tuned for this study. Training minimizes a weighted sum of energy and force losses, but the prefactors, the definition of each term (summed or averaged, per atom or per frame, squared or absolute) and the units are implementation-specific, so the nominal force-to-energy weights in Table~\ref{tab:loss}, which span more than four orders of magnitude, are not comparable across codes. Two further implementation details matter for the results. First, single-frame configurations are split differently: in MACE, NequIP and Allegro the far and pristine frames are assigned at random, whereas the DeePMD-kit and SevenNet launchers force them into training, and in ALIGNN-FF the far frame falls in the training set and the pristine sheet in the test set. Second, early stopping did not behave as configured in all codes: the patience setting did not terminate MACE training in version 0.3.17 (a known issue). GAP is fitted by a single linear solve on the full dataset and therefore has no validation curve. After training, each model was loaded into its ASE calculator and used to relax Hg at the hollow and far positions with the same BFGS settings as the DFT reference.

\begin{table}[!htbp]
\centering
\caption{Software and data handling of each framework. All models were trained from scratch on the same 81-frame dataset with split seed 123 where applicable.}
\label{tab:soft}
\footnotesize
\begin{tabular}{>{\raggedright\arraybackslash}p{\dimexpr 0.15\textwidth-2\tabcolsep\relax}>{\centering\arraybackslash}p{\dimexpr 0.21\textwidth-2\tabcolsep\relax}>{\centering\arraybackslash}p{\dimexpr 0.24\textwidth-2\tabcolsep\relax}>{\centering\arraybackslash}p{\dimexpr 0.21\textwidth-2\tabcolsep\relax}>{\centering\arraybackslash}p{\dimexpr 0.19\textwidth-2\tabcolsep\relax}}
\toprule
Framework & Code (version) & Split train/val(/test) & Far and pristine frames & Isolated-atom energies \\
\midrule
GAP & QUIP/GAP 0.10.3 & 100/0 (no validation) & Train & Explicit \textit{e}\textsubscript{0} \\
DeePMD & DeePMD-kit 3.2.0 (TensorFlow) & 90/10 random per composition & Forced to train & Fitted bias \\
ALIGNN-FF & alignn 2026.11.1 & 70/20/10 (56/16/8) & Far $\rightarrow$ train; pristine $\rightarrow$ test & Not used\textsuperscript{a} \\
NequIP & nequip 0.19.1 & 80/20 random & Random & Per-type shifts \\
Allegro & allegro 0.8.3 & 80/20 random & Random & Per-type shifts \\
MACE & mace-torch 0.3.17 & 80/20 random (65/16) & Random (far $\rightarrow$ val) & Explicit \textit{E}\textsubscript{0} \\
SevenNet & SevenNet 0.13.0 & 80/20 random (65/16) & Forced to train & Per-species shift \\
\bottomrule
\end{tabular}
\par\smallskip
\begin{minipage}{\textwidth}\scriptsize \textsuperscript{a}ALIGNN-FF is trained on energies relative to the isolated atoms, so its absolute energies differ from those of the other codes; energy differences are unaffected.\end{minipage}
\end{table}

\begin{table}[!htbp]
\centering
\caption{Model architecture of each framework. n/r: not recorded in the run log; --: not applicable.}
\label{tab:arch}
\footnotesize
\begin{tabular}{>{\raggedright\arraybackslash}p{\dimexpr 0.1389\textwidth-2\tabcolsep\relax}>{\centering\arraybackslash}p{\dimexpr 0.1389\textwidth-2\tabcolsep\relax}>{\centering\arraybackslash}p{\dimexpr 0.1875\textwidth-2\tabcolsep\relax}>{\centering\arraybackslash}p{\dimexpr 0.1736\textwidth-2\tabcolsep\relax}>{\centering\arraybackslash}p{\dimexpr 0.2222\textwidth-2\tabcolsep\relax}>{\centering\arraybackslash}p{\dimexpr 0.1389\textwidth-2\tabcolsep\relax}}
\toprule
Framework & Cutoff (\AA{}) & Angular order & Depth & Width / features & Parameters \\
\midrule
GAP & 6.0 & SOAP \textit{l}\textsubscript{max} = 6, \textit{n}\textsubscript{max} = 12 & -- & 1200 sparse points; $\zeta$ = 4 & -- \\
DeePMD & 6.0 (smooth from 0.5) & -- (se\_e2\_a) & Fitting net 3 $\times$ 240 & Embedding 25/50/100 & n/r \\
ALIGNN-FF & 5.0 (3-body 3.5) & Bond angles via line graph & 2 ALIGNN + 2 GCN & 64 hidden; 92 CGCNN features & 149 K \\
NequIP & 6.0 & Code default & Code default & Code default & 438 K \\
Allegro & 6.0 & $\ell$\textsubscript{max} = 1 (3-body) & 1 layer & 16 scalar, 8 tensor; 8 Bessel & 6.6 K \\
MACE & 6.0 & $\ell$\textsubscript{max} = 3; correlation 3 & 2 interactions & 32$\times$0e + 32$\times$1o; 8 Bessel & n/r \\
SevenNet & 6.0 & $\ell$\textsubscript{max} = 1 & 3 conv. layers & 32 channels & 67.7 K \\
\bottomrule
\end{tabular}
\end{table}

\begin{table}[!htbp]
\centering
\caption{Loss and optimization settings of each framework. SWA: stochastic weight averaging; EMA: exponential moving average (decay 0.999).}
\label{tab:loss}
\footnotesize
\begin{tabular}{>{\raggedright\arraybackslash}p{\dimexpr 0.15\textwidth-2\tabcolsep\relax}>{\centering\arraybackslash}p{\dimexpr 0.20\textwidth-2\tabcolsep\relax}>{\centering\arraybackslash}p{\dimexpr 0.19\textwidth-2\tabcolsep\relax}>{\centering\arraybackslash}p{\dimexpr 0.21\textwidth-2\tabcolsep\relax}>{\centering\arraybackslash}p{\dimexpr 0.09\textwidth-2\tabcolsep\relax}>{\centering\arraybackslash}p{\dimexpr 0.16\textwidth-2\tabcolsep\relax}}
\toprule
Framework & Force : energy weight & Optimizer, initial LR & LR schedule & Batch & Epochs (run) \\
\midrule
GAP & $\sigma$\textsubscript{F} 0.05 eV/\AA{}, $\sigma$\textsubscript{E} 0.5 meV & Linear solve & -- & -- & One-shot \\
DeePMD & 1000:0.02 $\rightarrow$ 1:2 & Adam, 10\textsuperscript{$-$3} & Linear warm-up from 10\textsuperscript{$-$4} (5000 steps); cosine to 10\textsuperscript{$-$7} & Auto & 85,000 steps \\
ALIGNN-FF & 100:10 (L1) & AdamW, 10\textsuperscript{$-$3} & OneCycle & 16 & 500 (500) \\
NequIP & 50:50 & Adam, 0.01 & None; EMA & 1 & 2000 (84)\textsuperscript{b} \\
Allegro & 50:50 & Adam, 0.01 & None; EMA & 1 & 2000 (116)\textsuperscript{b} \\
MACE & 100:1 $\rightarrow$ 100:10 (SWA) & Adam (AMSGrad), 0.01 & Plateau; SWA from 1000 & 16 & 1750 (1749) \\
SevenNet & 50:1 & Adam, 0.01 & Exponential, $\gamma$ = 0.99 & 4 & 1000 (1000) \\
\bottomrule
\end{tabular}
\par\smallskip
\begin{minipage}{\textwidth}\scriptsize \textsuperscript{b}Stopped early (patience 30).\end{minipage}
\end{table}

\section{Results and Discussion}\label{sec:results}
\subsection{Validation of the DFT reference}\label{sec:dftres}
Table~\ref{tab:dft} compares the present results with the all-electron (WIEN2k, LAPW, PBE+D3) values of \citet{fenta2021}. The present calculations reproduce the qualitative picture of the all-electron study: Hg is weakly physisorbed, the potential energy surface across the sheet is very flat (all sites lie within 7~meV), and the hollow site is the most stable. Binding is consistently stronger here, by about 31~meV, with correspondingly shorter equilibrium heights (by 0.08--0.12~\AA{}). This systematic shift is attributable mainly to the D4 versus D3 dispersion correction, with a smaller contribution from the pseudopotential versus all-electron treatment, and it does not alter the site ordering. The intermediate frame, started 5~\AA{} above the hollow site, relaxes back to $d_{\mathrm{eq}} = 3.340$~\AA{}, confirming that there is no competing metastable minimum at larger separation.

\begin{table}[!htbp]
\centering
\caption{DFT adsorption energies and equilibrium heights of a Hg adatom on graphene ($\theta$ = 1/18). Present work: Quantum ESPRESSO, PBE+D4, PAW. Reference: WIEN2k, LAPW, PBE+D3 \citep{fenta2021}.}
\label{tab:dft}
\footnotesize
\begin{tabular}{>{\raggedright\arraybackslash}p{\dimexpr 0.1597\textwidth-2\tabcolsep\relax}>{\centering\arraybackslash}p{\dimexpr 0.2431\textwidth-2\tabcolsep\relax}>{\centering\arraybackslash}p{\dimexpr 0.1493\textwidth-2\tabcolsep\relax}>{\centering\arraybackslash}p{\dimexpr 0.1493\textwidth-2\tabcolsep\relax}>{\centering\arraybackslash}p{\dimexpr 0.1493\textwidth-2\tabcolsep\relax}>{\centering\arraybackslash}p{\dimexpr 0.1493\textwidth-2\tabcolsep\relax}}
\toprule
Site & \textit{E}\textsubscript{ads} (eV)\newline This work & \textit{E}\textsubscript{ads} (eV)\newline Reference & \textit{d}\textsubscript{eq} (\AA{})\newline This work & \textit{d}\textsubscript{eq} (\AA{})\newline Reference \\
\midrule
Top & $-$0.210 & $-$0.178 & 3.378 & 3.46 \\
Bridge & $-$0.211 & $-$0.180 & 3.372 & 3.49 \\
Hollow & $-$0.217 & $-$0.186 & 3.346 & 3.45 \\
Off-center & $-$0.212 & -- & 3.363 & -- \\
\bottomrule
\end{tabular}
\end{table}

\begin{figure}[!htbp]
\centering
\figfile{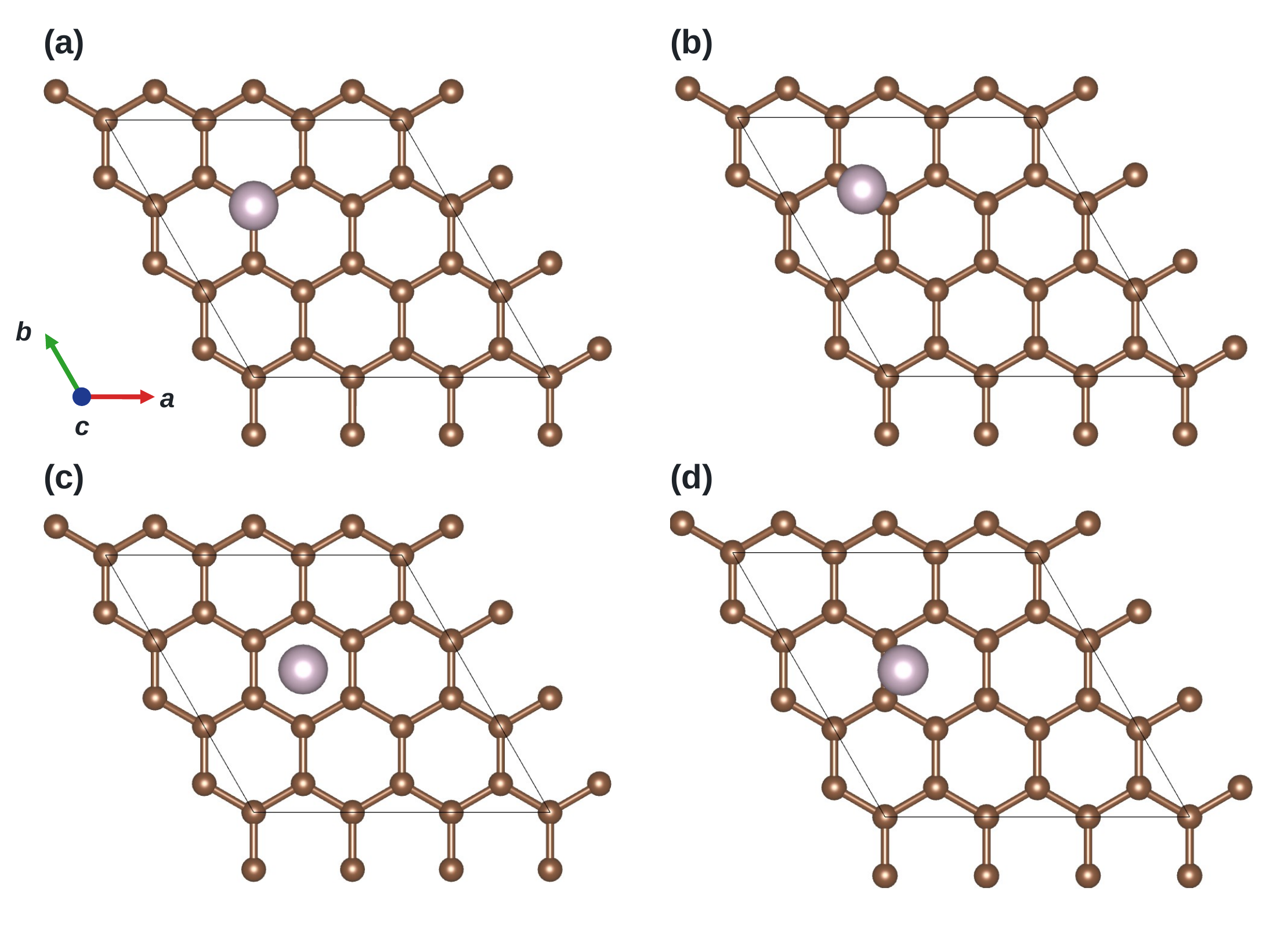}
\caption{DFT (PBE+D4) optimized geometries of a Hg adatom on graphene, viewed along $c$, at the (a) top, (b) bridge, (c) hollow and (d) off-center sites; the black lines mark the $3\times3$ supercell. Adsorption energies, equilibrium heights and shortest Hg--C distances are: (a) $E_{\mathrm{ads}} = -0.210$~eV, $d_{\mathrm{eq}} = 3.378$~\AA{}, $d_{\mathrm{Hg-C}} = 3.393$~\AA{}; (b) $-0.211$~eV, 3.372~\AA{}, 3.459~\AA{}; (c) $-0.217$~eV, 3.346~\AA{}, 3.639~\AA{}; (d) $-0.212$~eV, 3.363~\AA{}, 3.477~\AA{}.}
\label{fig:struct}
\end{figure}

Figure~\ref{fig:struct} shows the optimized geometries. Adsorption leaves the graphene lattice essentially unperturbed: C--C bonds remain 1.418~\AA{}, and the out-of-plane buckling of the sheet is below 0.025~\AA{} at all sites. The shortest Hg--C distance increases from 3.393~\AA{} at the top site (one neighbor) to 3.459~\AA{} at the bridge site (two neighbors), 3.477~\AA{} at the off-center site and 3.639~\AA{} at the hollow site (six equivalent neighbors). The hollow site thus binds most strongly while keeping Hg furthest from any individual C atom, consistent with dispersion-dominated physisorption rather than a directional bond. In the far frame, Hg lies midway between the sheet and its periodic image, 7.5~\AA{} from each.

\subsection{Training behavior and static errors}\label{sec:static}
\begin{figure}[!htbp]
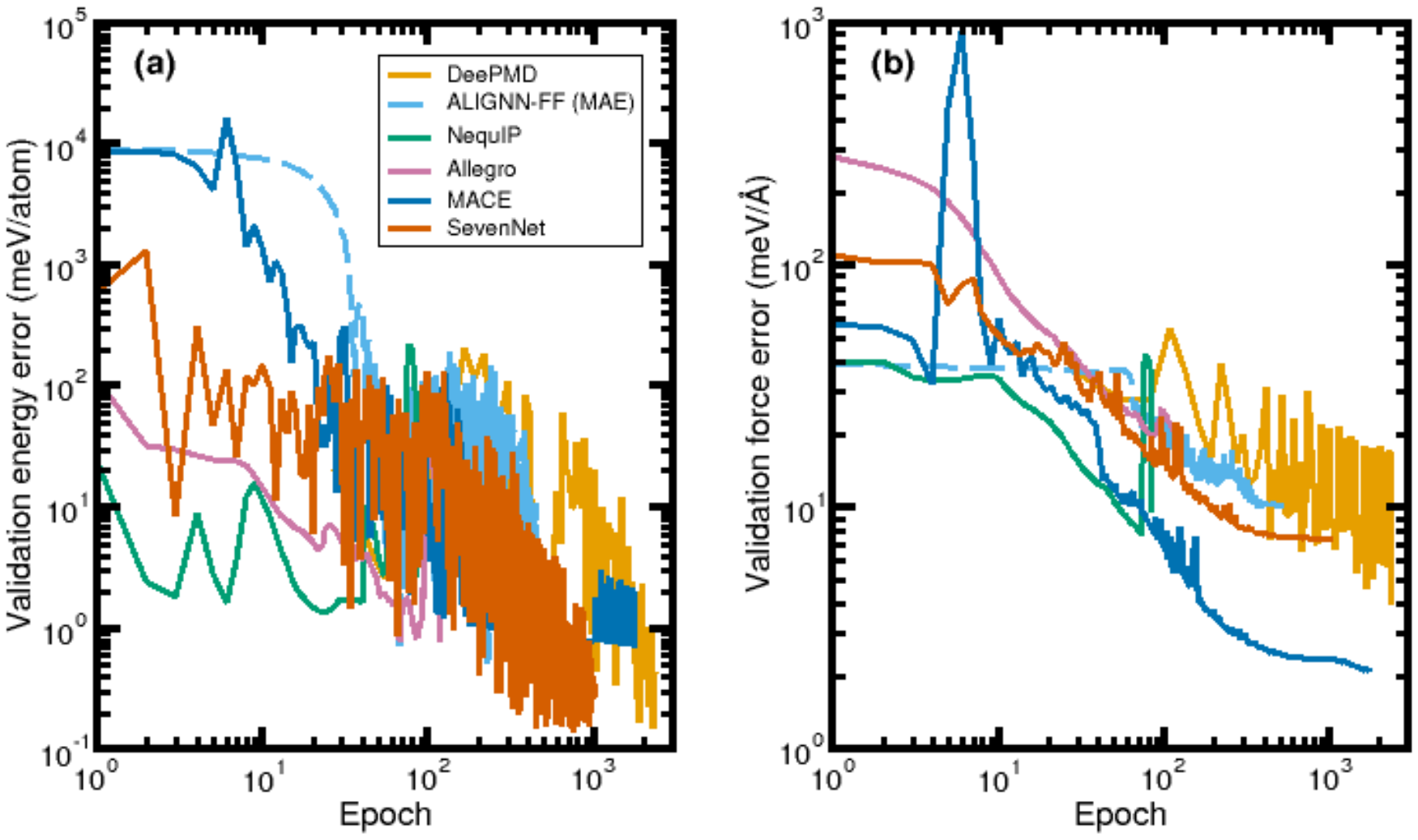

\centering
\figfile{figures/fig3_learning_curves.png}
\caption{Validation (a) energy and (b) force errors during training for all frameworks except GAP, which is fitted in a single step. All curves are RMSEs except ALIGNN-FF (dashed), whose log records weighted L1 losses; these are shown as MAEs after dividing out the loss weights. Energy errors are per atom. The SevenNet force error is a vector-norm RMSE, a factor of $\sqrt{3}$ larger than the component-wise RMSE of the other codes. For DeePMD-kit, which logs training steps, the abscissa is converted to epochs (batch size 2, 73 training frames). NequIP and Allegro stopped early.}
\label{fig:learn}
\end{figure}

Figure~\ref{fig:learn} shows the validation energy and force errors during training, and Table~\ref{tab:perf} collects the final validation errors together with the adsorption properties. By the usual static metrics every potential shows sufficient accuracy: validation energy RMSEs are 0.3--2.8~meV/atom and force RMSEs 2--20~meV/\AA{}, with MACE lowest for forces (2.1~meV/\AA{}). The MACE value in Table~\ref{tab:perf} is for the selected checkpoint and is lower than the last point of its learning curve. Validation sets and checkpoint selection differ between codes, so small differences between these errors should not be over-interpreted.

\begin{table}[!htbp]
\centering
\caption{Performance of each MLIP against the DFT (PBE+D4) reference and the all-electron result. Validation errors are for the saved checkpoint; $E_{\mathrm{ads}}$ and $d_{\mathrm{eq}}$ are from BFGS relaxations at the hollow site (maximum force 0.01~eV/\AA{}). $\Delta$ denotes MLIP minus DFT; positive $\Delta E_{\mathrm{ads}}$ means weaker binding.}
\label{tab:perf}
\footnotesize
\begin{tabular}{>{\raggedright\arraybackslash}p{\dimexpr 0.1736\textwidth-2\tabcolsep\relax}>{\centering\arraybackslash}p{\dimexpr 0.1389\textwidth-2\tabcolsep\relax}>{\centering\arraybackslash}p{\dimexpr 0.1389\textwidth-2\tabcolsep\relax}>{\centering\arraybackslash}p{\dimexpr 0.1389\textwidth-2\tabcolsep\relax}>{\centering\arraybackslash}p{\dimexpr 0.1389\textwidth-2\tabcolsep\relax}>{\centering\arraybackslash}p{\dimexpr 0.1319\textwidth-2\tabcolsep\relax}>{\centering\arraybackslash}p{\dimexpr 0.1389\textwidth-2\tabcolsep\relax}}
\toprule
Model & Val. \textit{E} RMSE (meV/atom) & Val. \textit{F} RMSE (meV/\AA{}) & \textit{E}\textsubscript{ads} (eV) & $\Delta$\textit{E}\textsubscript{ads} (meV) & \textit{d}\textsubscript{eq} (\AA{}) & $\Delta$\textit{d}\textsubscript{eq} (\AA{}) \\
\midrule
WIEN2k (PBE+D3) & -- & -- & $-$0.186 & +31 & 3.450 & +0.104 \\
QE (PBE+D4) & ref. & ref. & $-$0.217 & 0 & 3.346 & 0 \\
GAP & --\textsuperscript{e} & --\textsuperscript{e} & $-$0.217 & 0 & 3.347 & +0.001 \\
DeePMD & 0.4\textsuperscript{d} & 4.1\textsuperscript{d} & $-$0.177 & +40 & 3.338 & $-$0.007 \\
ALIGNN-FF & 1.0\textsuperscript{c} & 13.9\textsuperscript{c} & $-$0.208 & +9 & 3.395 & +0.050 \\
NequIP & 2.8 & 9.8 & $-$0.176 & +41 & 3.345 & $-$0.001 \\
Allegro & 0.8 & 19.6 & $-$0.219 & $-$2 & 3.341 & $-$0.005 \\
MACE & 0.8 & 2.1 & $-$0.163 & +55 & 3.350 & +0.004 \\
SevenNet & 0.3 & 7.5\textsuperscript{f} & $-$0.180 & +37 & 3.330 & $-$0.015 \\
\bottomrule
\end{tabular}
\par\smallskip
\begin{minipage}{\textwidth}\scriptsize \textsuperscript{c}Test set, off-center frames only (RMSE computed from the saved predictions). \textsuperscript{d}Final step. \textsuperscript{e}No validation set; all frames used for training. \textsuperscript{f}SevenNet reports the RMSE of the force vector; the component-wise value, comparable with the other codes, is 4.3~meV/\AA{}.\end{minipage}
\end{table}

\subsection{Adsorption properties and the dissociation limit}\label{sec:ads}
\begin{figure}[!htbp]
\centering
\figfile{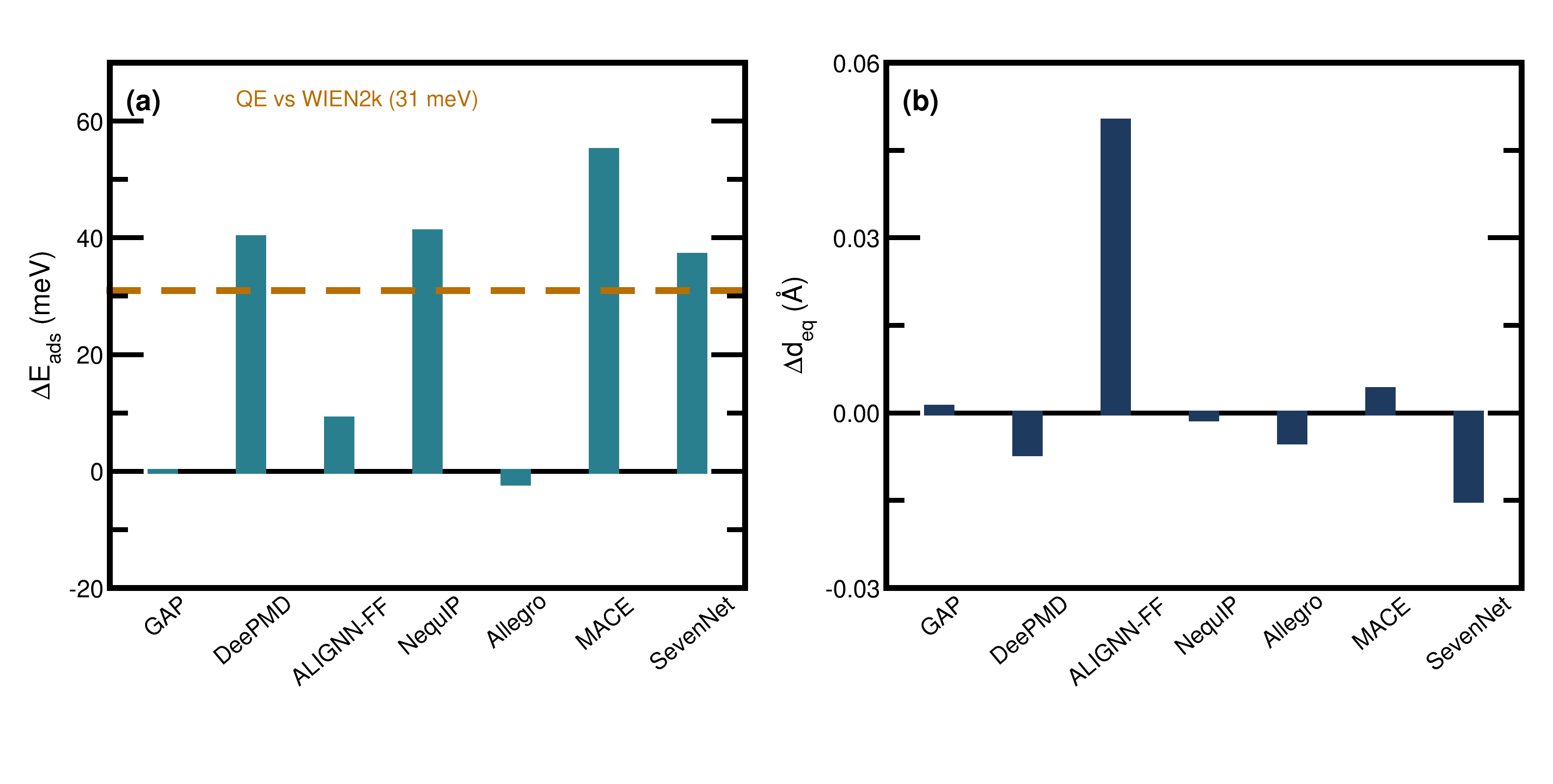}
\caption{Deviation of the MLIP-predicted (a) adsorption energy and (b) equilibrium height at the hollow site from the DFT reference ($E_{\mathrm{ads}} = -0.217$~eV, $d_{\mathrm{eq}} = 3.346$~\AA{}). Positive $\Delta E_{\mathrm{ads}}$ means weaker binding than DFT. The dashed line in (a) marks the 31~meV difference between the present PBE+D4 result and the all-electron PBE+D3 reference \citep{fenta2021}.}
\label{fig:dev}
\end{figure}

All potentials relax Hg to a hollow-site height within 0.05~\AA{} of DFT, and all except ALIGNN-FF within 0.02~\AA{}. The equilibrium geometry, which is governed by the forces, is therefore reproduced well by every architecture. The adsorption energy tells a different story (Fig.~\ref{fig:dev}). GAP, Allegro and ALIGNN-FF agree with DFT to within 10~meV, whereas MACE, NequIP, DeePMD and SevenNet underbind Hg by 37--55~meV, an error larger than the 31~meV difference between the present DFT and the all-electron reference. The model with the lowest force error, MACE, has the largest adsorption-energy error.

Separating the two terms of Eq.~\eqref{eq:eads} locates the problem. For MACE, DeePMD and SevenNet the hollow-site energy is within 10~meV of DFT, but the far-configuration energy is 37--45~meV too low; NequIP is offset in both (by 47~meV at the hollow site and 88~meV at the far site). The dissociation limit is represented by one frame out of 81. With the random split it fell in the MACE validation set, so that model never trained on it; in DeePMD and SevenNet the launcher forces it into training, but there it is one energy among 65--75 frames and is only weakly constrained. GAP, trained on every frame with a tight energy regularizer ($\sigma_E = 0.5$~meV), reproduces it almost exactly, although this agreement is partly in-sample, since GAP had no held-out data. Physically, a Hg atom 7.5~\AA{} from the sheet lies beyond the 6~\AA{} cutoff, so the energy of that configuration is set largely by the learned isolated-atom contributions.

It should also be noted that a per-atom energy error that looks negligible can be large for a property defined as an energy difference, e.g. 40~meV over the 19-atom cell is only 2~meV/atom, comparable to the reported validation errors. Reference configurations that define a target property must therefore be sampled densely and placed in training deliberately, and validation should be performed on the physical quantities of interest, not only on per-frame errors. For the present system, the remedy is to add several configurations along the desorption coordinate, for example from 4 to 10~\AA{}.

\subsection{Implications for superheavy elements}\label{sec:she}
The Hg/graphene results translate into concrete requirements for SHE potentials. Because adsorption enthalpies are the quantity measured in SHE chemistry experiments \citep{eichler2007,yakushev2014}, the reference set must sample the full desorption coordinate, not only the region near the minimum, and the isolated-atom and far-separation energies must be placed in training explicitly. Uncertainty-driven active learning \citep{vandermause2020} is the natural way to extend such data efficiently; the far-configuration discrepancy found here is exactly the kind of gap that disagreement within a committee of the models trained in this work would flag. The reference calculations must also contain the relevant relativistic physics, because an MLIP reproduces only what is present in its training data. SOC is negligible for Hg on graphene \citep{fenta2021}, but it is not expected to be negligible for Cn and Fl, whose adsorption is treated with two-component relativistic DFT \citep{pershina2022,ryzhkov2025}. The next step is therefore to generate reference data at the proper level of theory, and to train potentials on it with the workflow illustrated here. D3 and D4 dispersion parameters are now available for elements 1--103 and 112--118 \citep{trombach2019,wittmann2024}, as implemented in the dftd4 and s-dftd3 codes \citep{dftd4code}. The corresponding DFT dataset can be generated either with all-electron codes or with plane-wave codes, using the PAW potentials of \citet{trombach2019} (VASP) or the norm-conserving pseudopotentials of \citet{tantardini2024} (Quantum ESPRESSO, ABINIT).

The present study has limitations. The dataset is small and drawn from relaxation trajectories only, so configurations are highly correlated and the hollow minimum lies within the training distribution; the results therefore test reproduction of a well-sampled potential energy surface and behavior at its sparsely sampled edge, not transferability. No molecular-dynamics stability, diffusion-barrier or timing tests are included. A production potential would add finite-temperature snapshots, several configurations along the desorption path, larger supercells and a grouped (trajectory-wise) validation split with an independent test set. The workflow is structured so that each of these extensions requires only additional DFT data and no change to the training workflow.

\section{Conclusions}\label{sec:concl}
We have trained seven MLIP architectures from scratch on a narrow PBE+D4 dataset for Hg, the lighter homologue of Cn, adsorbed on graphene. The reference data reproduce the site ordering of all-electron calculations. Every trained architecture reproduces the equilibrium height on the most stable adsorption site to within 0.05~\AA{}, but adsorption energies differ by up to 55~meV, a spread traced to sparse sampling of the dissociation limit rather than to the architectures themselves. The model with the lowest force error has the largest adsorption-energy error, showing that standard per-frame validation metrics are not sufficient for weakly bound adsorbates. For SHEs, reference data remain scarce, and development of narrow but targeted MLIPs can help in describing computationally expensive thermodynamic processes and amorphous adsorbates, that are not tractable with DFT alone.

\section*{Data Availability}
All DFT inputs and outputs, conversion and launcher scripts, configuration files, trained models and evaluation outputs are available at \url{https://github.com/dipayanster/MatScProjects/tree/main/MLIP_training_tutorial}.

\section*{Acknowledgments} The calculations were carried out using the "Govorun" supercomputer at the Meshcheryakov Laboratory of Information Technologies, Joint Institute for Nuclear Research (JINR), Dubna.

\section*{ORCID}
\begin{flushleft}
Shiladitya Karmakar -- \url{https://orcid.org/0000-0003-2728-9943}\\

Miroslav Ilia\v{s} -- \url{https://orcid.org/0000-0002-8038-6489}\\

Dipayan Sen -- \url{https://orcid.org/0000-0002-9864-0692}
\end{flushleft}

\bibliographystyle{unsrtnat}
\bibliography{references}

\end{document}